\RequirePackage[OT1]{fontenc}
\documentclass[conference]{IEEEtran}
\IEEEoverridecommandlockouts
\usepackage{cite}
\usepackage{amsmath,amssymb,amsfonts}
\usepackage{algorithmic}
\usepackage{graphicx}
\usepackage{textcomp}
\usepackage{url}
\usepackage{xcolor}
\usepackage{xspace}
\usepackage{threeparttable}
\usepackage{makecell}
\usepackage{array}

\def\BibTeX{{\rm B\kern-.05em{\sc i\kern-.025em b}\kern-.08em
    T\kern-.1667em\lower.7ex\hbox{E}\kern-.125emX}}

\newif\ifblind
\blindfalse

\ifblind
    \newcommand{\sysname}{System X\xspace}
    \newcommand{\Funding}{OAC-XXXXXXX\xspace}
\else
    \newcommand{\sysname}{PEAK\xspace}
    \newcommand{\Funding}{OAC-2402542\xspace}
\fi

\renewcommand{\arraystretch}{0.96}

\begin{document}

\title{Heart Skips a Beat: Unified Cost-Adaptive Profiling}

\ifblind
    \author{\IEEEauthorblockN{Anonymous Authors}
    \IEEEauthorblockA{Anonymous Affiliation}}
\else
    \author{\IEEEauthorblockN{Yuheng Chen}
    \IEEEauthorblockA{\textit{Texas Advanced Computing Center} \\
    \textit{The University of Texas at Austin}\\
    Austin, TX, USA \\
    yuheng.chen@utexas.edu \\
    0009-0004-7612-1383}
    \and
    \IEEEauthorblockN{Chun-Yaung Lu}
    \IEEEauthorblockA{\textit{Texas Advanced Computing Center} \\
    \textit{The University of Texas at Austin}\\
    Austin, TX, USA \\
    alu@tacc.utexas.edu \\
    0000-0002-1007-1828}
    \and
    \IEEEauthorblockN{Yinzhi Wang}
    \IEEEauthorblockA{\textit{Texas Advanced Computing Center} \\
    \textit{The University of Texas at Austin}\\
    Austin, TX, USA \\
    yinzhi.wang.cug@gmail.com \\
    0000-0001-8505-0223}
    }
\fi

\maketitle

\begin{abstract}
As High-Performance Computing (HPC) applications scale, function-level profiling must reveal useful performance behavior without substantially changing the execution it measures. Instrumentation cost varies with function activity and invocation frequency, and many individually affordable targets can collectively exceed a profiling budget. Fixed monitoring intervals can delay intervention when that cost rises quickly. These challenges are particularly relevant to instrumentation-based profiling of large-scale HPC applications, where controlling runtime perturbation is essential.

We extend \sysname from independent per-target adaptation to a unified runtime control loop that combines an aggregate profiling budget, rate-aware target prioritization, and adaptive heartbeat pacing. The budget coordinates detachment and reattachment across active functions. Rate-aware prioritization ranks targets by changes in their estimated profiling pressure, while adaptive pacing adjusts the frequency of control decisions based on budget deviation and pressure growth. Together, these mechanisms adapt which functions are measured and when those decisions are reconsidered as application behavior changes.

On the MILC lattice-QCD application at 2048 Frontera nodes, \sysname directly profiles the executable with 5.8\% measured wall-clock overhead, versus 21.3\% for TAU's source-recompiled instrumentation. Both profilers identify the same major computational hotspots and capture an increasing share of collective communication at scale. In a separate 512-node comparison using a fixed 193-function target set, coordinated control reduces measured wall-clock overhead from 17.3\% with target-local control to approximately 3.8\%. Controlled workloads characterize cross-target budget allocation and adaptive heartbeat behavior under changing profiling pressure and quiet execution. These results demonstrate that coordinated runtime control can retain useful fine-grained performance information while limiting profiling cost at the evaluated scales.
\end{abstract}

\begin{IEEEkeywords}
Program profiling, Performance evaluation, Software tools, HPC
\end{IEEEkeywords}

\section{Introduction}

As HPC applications use larger systems, profiling must reveal where execution time goes without obscuring the answer through measurement cost. Function-level instrumentation identifies costly routines and changes in their time shares, but every measured call adds work. Many functions may be active at once, and execution can move from a quiet phase to a burst of frequent calls before a fixed measurement policy responds. Keeping perturbation small while retaining useful observations is a runtime control problem.

The difficulty is collective as well as temporal. A function may be affordable to profile on its own while the combined cost of hundreds exceeds a practical budget. Detaching instrumentation limits cost but hides some calls; restoring it recovers coverage. An aggressive policy suppresses too many functions, while a slow one preserves measurements after their combined cost becomes disruptive. The controller must decide which functions to measure and how often to reconsider those decisions. Throughout this paper, a \emph{target} is an instrumentable function or routine. An attached target is measured when called; a detached target still executes without measurement. A profiling \emph{budget} specifies a desired profiling-cost ratio for an individual target or the attached set.

\ifblind
    Previous work~\cite{peak_2023, 10.1145/3731599.3767521}
\else
    \sysname~\cite{peak_2023, 10.1145/3731599.3767521, peak_github}
\fi
profiles existing binaries without source access or recompilation and adapts instrumentation through heartbeat-driven detachment and reattachment of individual targets. That control provides a basis for reversible measurement, but a collection of independent target decisions has no aggregate view of the instrumentation it leaves attached. A fixed heartbeat interval also imposes the same monitoring schedule on a stable phase and a rapidly changing one. These limitations motivate a controller that manages the attached set as a shared resource and changes its own decision cadence with the application.

We extend \sysname with a unified runtime control loop. An attached-set budget coordinates detach and reattach decisions across targets within each process. The controller checks current attached-set pressure against the budget and uses each target's recent pressure growth to prioritize detachment and reattachment. Adaptive heartbeat pacing uses budget deviation and the pressure trend to adjust how frequently the controller reevaluates the attachment state. In combination, these mechanisms determine \emph{what} to measure and \emph{when} to revisit that choice as execution changes.

This paper makes four contributions:
\begin{enumerate}
    \item \textbf{Unified budgeting and coordination.} We develop an attached-set budget that regulates the combined pressure of active targets while retaining per-target adaptation. This lets the controller act on aggregate cost without abandoning the finer control of individual functions.
    \item \textbf{Rate-aware target selection.} We incorporate each target's recent pressure growth into the choice of instrumentation to suppress or restore, alongside its current contribution and the budget-admission decision.
    \item \textbf{Adaptive decision pacing.} We make the heartbeat interval respond to both the present budget deviation and the rate at which attached-set pressure changes, allocating more control activity to changing phases and less to stable periods.
    \item \textbf{Evaluation from controlled workloads to MILC.} Controlled experiments isolate the effects of aggregate budgeting and heartbeat pacing on coverage and cost. On MILC at 2048 Frontera nodes, \sysname retains the dominant hotspot structure with 5.8\% measured wall-clock overhead, compared with 21.3\% for TAU. A fixed-target MILC comparison further isolates the effect of coordinated control.
\end{enumerate}

After describing the design, we use controlled workloads to characterize cross-target budget allocation and heartbeat behavior under changing execution conditions. We then evaluate the profiler on MILC to measure end-to-end overhead and examine function-level profiles at scale.

\section{Background and Related Work}

\subsection{Profiling Approaches in HPC}

HPC profilers collect performance data through sampling, instrumentation, or a combination of the two. Sampling-based tools, such as HPCtoolkit~\cite{10.5555/1753228.1753233} and Linaro MAP~\cite{10.1007/978-3-319-16012-2_2}, infer performance behavior statistically and usually incur relatively low overhead, but they may miss short-lived events or fine-grained function behavior. Instrumentation-based tools, such as TAU~\cite{10.1177/1094342006064482}, Score-P~\cite{10.1007/978-3-642-24025-6_8}, Caliper~\cite{boehme2016caliper}, and Scalasca~\cite{geimer2010scalasca}, insert measurement logic directly into the execution path and therefore provide more precise event-level information, at the cost of higher runtime perturbation. Hybrid tools, such as Intel VTune~\cite{reinders_vtune_2005}, combine both approaches to balance broad insight with detailed measurement. Once fine-grained instrumentation is enabled, the profiler must still manage the cost of observing the program itself, a concern also documented in comparative measurements of MPI profiling tools~\cite{zarubin2026reasoning}.

\subsection{Dynamic Binary Instrumentation for Runtime Function-Level Profiling}

Dynamic Binary Instrumentation (DBI) collects function-level execution data without source-code changes or recompilation. By rewriting or intercepting code during execution, it can observe production binaries and optimized libraries whose source may be unavailable. Frameworks including PIN~\cite{10.1145/1065010.1065034}, DynamoRIO~\cite{10.5555/776261.776290}, Dyninst~\cite{10.1145/2024569.2024572}, and Frida~\cite{VanGundy07} provide mechanisms for inserting measurement code into existing binaries.

Trampoline-based interception redirects control at a target's entry to injected instrumentation, then returns execution to the original program path~\cite{10.1145/1065010.1065034,10.5555/776261.776290}. It requires executable space for the injected code and modification of the entry sequence. This enables function-level observation, but the interception and measurement costs can dominate short, frequently invoked routines. Score-P's LLVM XRay interface can activate probes in a compiler-prepared binary~\cite{scorep_instrumentation}. The probes can thus be activated selectively, but the binary must first be prepared by the compiler.

\sysname uses binary-level interception together with dynamic detachment and reattachment. These operations turn instrumentation from an observation mechanism into an actuator for runtime cost control. The policy must then decide which targets to measure and when to change their attachment state.

\subsection{Controlling Profiling Overhead}
\label{sec:overhead_control}

Overhead-control policies differ in what they adapt and when feedback takes effect. Scope selection uses filters or prior measurements to choose the regions to observe. Score-P supports compile-time and runtime filtering and selective recording~\cite{10.1007/978-3-642-24025-6_8,scorep_instrumentation}. HPE CrayPat's Automatic Profiling Analysis uses a sampling run to select significant functions for a subsequent, selectively instrumented run~\cite{craypat_apa}.

Within a run, function-local throttling and trace summarization act on different objects. TAU disables profiling of short, frequently called functions using observed call counts and inclusive time per call~\cite{10.1177/1094342006064482,tau_throttle}. Extrae supports Dyninst-based instrumentation of existing binaries~\cite{extrae_examples}; its burst mode instead filters computation intervals by duration to reduce trace detail~\cite{extrae_bursts}. Although such trace reduction may lower data-processing and storage costs, it differs from dynamically detaching instrumentation targets to regulate profiling overhead.

Paradyn regulates instrumentation cost using a user-defined perturbation threshold~\cite{hollingsworth1998cost}, while FlexInstru controls overhead through process-level attachment/detachment and instrumentation sampling~\cite{flexinstru2026}.

Earlier \sysname designs progress from a fixed call budget~\cite{peak_2023} to heartbeat-driven detachment and reattachment for individual targets~\cite{10.1145/3731599.3767521}. Our focus is the joint control of function-level instrumentation and heartbeat pacing under a unified profiling budget.

\section{Architecture}
\label{Architecture}
This section describes how we extend \sysname's original per-target adaptive profiling mechanism with unified coordination and adaptive heartbeat pacing. Pressure estimation, target prioritization, and heartbeat pacing work together in one feedback loop: pressure and priority guide instrumentation detachment and reattachment, while pacing sets how frequently the runtime evaluates those decisions.

\subsection{Overview}

At a high level, the system consists of two interacting parts. On the program side, instrumented target functions execute under the current attachment state and accumulate profiling statistics. On the control side, a dedicated heartbeat thread periodically wakes up, reads those statistics, and updates the decisions that determine how profiling should adapt to the current workload.

The control loop combines two measurement-control layers with adaptive heartbeat pacing. The per-target layer retains \sysname{}'s original fine-grained control, while the unified layer coordinates targets within each process; each MPI rank maintains its own budget and heartbeat. Adaptive pacing changes how frequently the controller evaluates both layers, allowing faster reaction during bursts and less frequent checks during stable execution. Rank-level profiles are combined only for reporting.

\begin{figure}[ht]
  \centering
  \includegraphics[width=\linewidth]{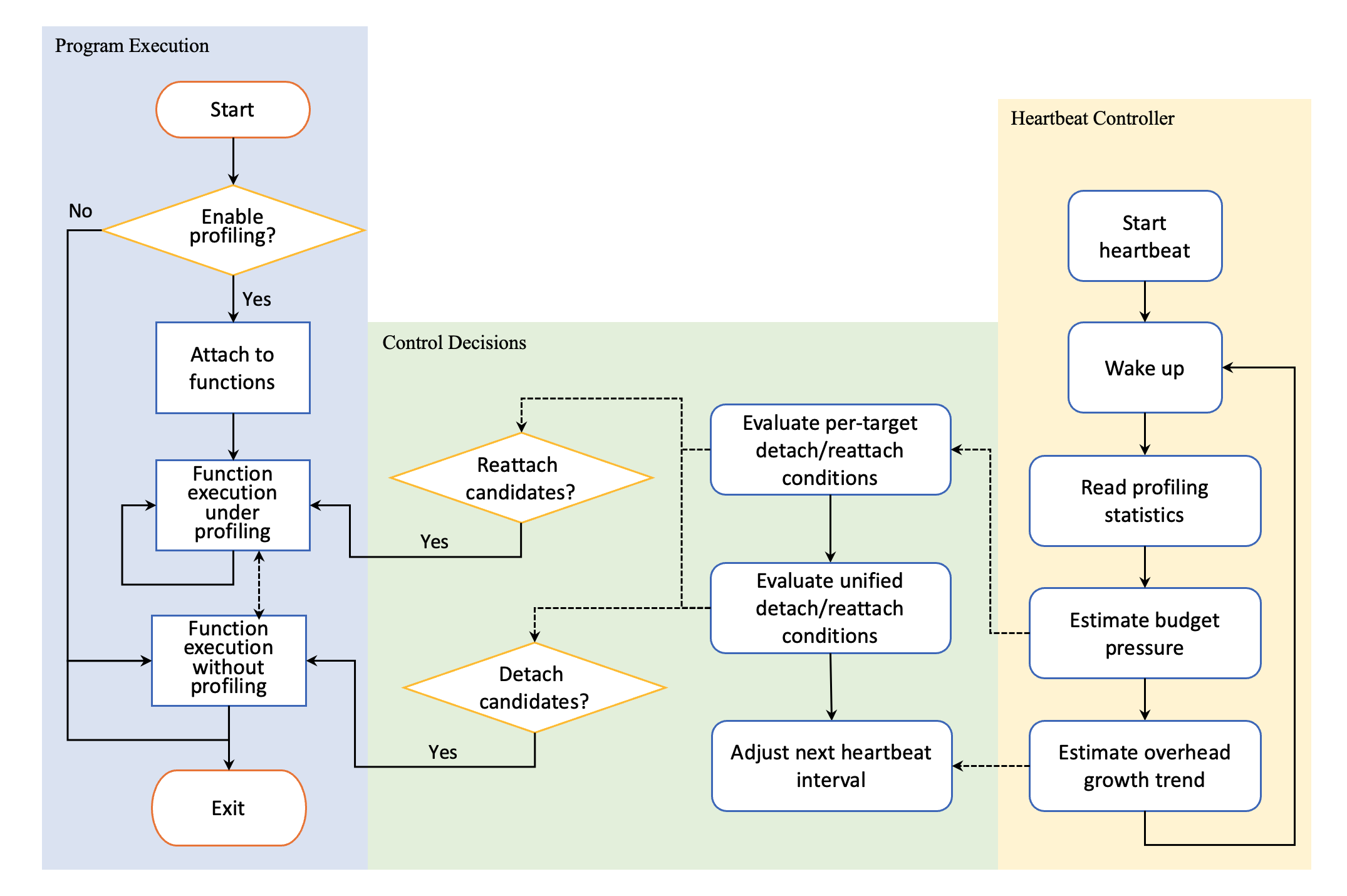}
  \caption{The workflow of the Heartbeat Mechanism in \sysname.}
  \label{fig:heartbeat_overview}
\end{figure}

Figure~\ref{fig:heartbeat_overview} shows how runtime profiling statistics feed attachment decisions and the pacing of subsequent heartbeat cycles.

\subsection{Local Per-target Control}
\sysname{}'s original adaptive profiling mechanism operates at the granularity of individual targets. For each instrumented target, the runtime maintains a local attachment state and uses periodic heartbeat checks to decide whether profiling should remain enabled. This per-target mechanism provides fine-grained regulation before unified coordination is applied.

The local controller estimates the overhead contribution of profiling using an internal profile ratio, which compares the accumulated profiling cost against the total application execution time. In simplified form, the ratio can be written as

\begin{equation}
\label{eq:local_profile_ratio}
r_i(t)
=
\frac{n_i(t)\, c_p}{t}
+
\frac{\delta_i(t)}{t}
\end{equation}

Here, \(r_i(t)\) denotes the local profile ratio of target \(i\) at time \(t\), \(n_i(t)\) is the accumulated number of profiled calls to target \(i\) across threads up to time \(t\), \(c_p\) is the estimated profiling overhead per call, \(t\) is the total application execution time, and \(\delta_i(t)\) is the accumulated reattachment overhead for target \(i\) up to time \(t\). The first term estimates the accumulated overhead induced by instrumented calls, while the second term accounts for additional control overhead due to reattachment. This unamortized control signal is distinct from the thread-amortized reporting metric in Section~\ref{sec:metrics}. This ratio is compared against a user-specified target profiling ratio. When the estimated overhead exceeds the target, the corresponding target is marked for detachment so that instrumentation cost can be reduced. When the runtime condition later becomes favorable again, detached targets may be reattached after several heartbeat intervals.

This original target-level mechanism remains intact and provides the foundation for the unified coordination described next.

\subsection{Unified Budgeting}
Local control lacks a unified view of profiling cost. With many simultaneously active targets, individually acceptable costs can accumulate into excessive overhead. Unified budgeting addresses this limitation by coordinating detach/reattach decisions across targets.

In the controlled allocation experiments, at each heartbeat cycle, \sysname computes a per-target profiling ratio for every instrumented target and aggregates the ratios of all currently attached targets into a unified profiling ratio. Formally, the unified profiling ratio is defined as
\begin{equation}
\label{eq:unified_profile_ratio}
R(t)=\sum_{i\in\mathcal{A}} r_i(t)
\end{equation}
where \(\mathcal{A}\) is the attached-target set. We call \(R(t)\) the \emph{attached-set profiling pressure}: an internal signal for attachment decisions, distinct from measured wall-clock overhead.

The unified budgeting mechanism compares \(R(t)\) against a user-specified unified target ratio, denoted by \(R_u\). When the unified ratio rises sufficiently above the target, \sysname initiates unified detachment to reduce aggregate profiling cost. Conversely, when the unified ratio falls back into a safe region, detached targets become eligible for reattachment so that profiling coverage can be restored. The specific prioritization and selection of which targets to detach or reattach are described in the following subsection; here, we focus on the unified conditions that trigger these actions.

To avoid oscillatory behavior near the budget threshold, \sysname uses separate detach and reattach conditions controlled by two factors. Intuitively, these factors create a hysteresis band around the unified target ratio. Let \(R_u\) denote the configured unified target ratio, \(\alpha_d\) denote the unified detach factor, and \(\alpha_r\) denote the unified reattach factor. Then unified detachment is triggered when
\begin{equation}
\label{eq:global_detach_condition}
R(t)>\alpha_d R_u,
\end{equation}
whereas reattachment is allowed only when
\begin{equation}
\label{eq:global_reattach_condition}
R(t)<\alpha_r R_u.
\end{equation}

Using distinct thresholds for detachment and reattachment reduces repeated target toggling when the unified profiling ratio fluctuates around the target. Thus, \(R_u\) is the operating target of the feedback mechanism. Unified budgeting complements the original per-target mechanism by coordinating aggregate profiling activity.

\subsection{Rate-aware Prioritization}

Unified budgeting determines when detachment or reattachment should be triggered. Target selection combines a budget-admission test with a priority ordering. The controlled workloads exercise rate-aware ordering: when multiple targets are simultaneously eligible, \sysname prioritizes them according to the growth rate of their profiling pressure, while the admission test accounts for their current contribution. This ordering lets the controller respond to both the current cost and its recent trend.

For each target \(i\), \sysname maintains both its current profiling ratio \(r_i(t)\) and its recent rate of change \(\rho_i(t)\). The rate is computed as a discrete-time derivative:
\begin{equation}
\label{eq:rate_definition}
\rho_i(t)=\frac{r_i(t)-r_i(t-\Delta t)}{\Delta t}
\end{equation}
where $\Delta t$ is the elapsed time since the previous heartbeat observation for that target. Intuitively, \(\rho_i(t)\) captures how quickly the target's profiling pressure contribution is increasing or decreasing. A large positive rate indicates that the target is rapidly becoming more expensive, while a small or negative rate suggests a stable or declining contribution.

Under this rate-based priority rule, \sysname first collects all currently attached targets and sorts them in descending order of \(\rho_i(t)\). The controller then iteratively selects targets from the top of this ordering until the projected unified profiling ratio falls back below the unified budget. This policy gives higher priority to targets whose pressure contribution is increasing most rapidly. Unlike a ratio-only ordering, this ordering incorporates the recent trend, aiming to suppress targets that pose a near-future risk of driving the system further above its target ratio.

For reattachment under this priority rule, \sysname considers detached targets and prioritizes them according to their maintained rate snapshots. Since detached targets no longer accumulate new profiled calls, their ratios are recomputed using the previously accumulated cost over an increasing total execution time, causing their estimated overhead pressure to decay over time. Candidates are considered in ascending order of their maintained rate snapshots and admitted only when their estimated contributions satisfy the unified budget condition.

The motivation for using \(\rho_i(t)\) rather than only \(r_i(t)\) is that the current ratio describes the present overhead state, while the rate adds information about its trajectory. Two targets can have similar current ratios but different dynamics: one may be stable while the other is rising rapidly. Incorporating the rate lets the unified controller distinguish those cases when deciding where to reduce or restore profiling effort.

\subsection{Rate-aware Heartbeat Control}

The adaptive heartbeat in \sysname follows a simple intuition: accelerate under rising profiling pressure and relax during stable execution. A fixed heartbeat interval cannot vary this monitoring effort across phases. To address this issue, \sysname uses a rate-aware heartbeat control mechanism that dynamically adjusts the interval between successive heartbeat cycles.

\subsubsection{State Variables}

The controller responds to two aspects of system condition: how much pressure is currently present, and how quickly that pressure is changing. Accordingly, the heartbeat pacing logic is driven by two state variables: the attached-set pressure growth rate and the normalized budget error. Let \(R(t)\) denote the attached-set profiling pressure at time \(t\). The raw unified rate is computed as
\begin{equation}
\label{eq:unified_rate}
\rho_u(t)=\frac{R(t)-R(t-\Delta t)}{\Delta t}
\end{equation}
where $\Delta t$ is the time since the previous heartbeat; detachment can also lower $R(t)$.

Because instantaneous rate estimates can fluctuate significantly from one heartbeat to the next, \sysname applies exponential moving average (EMA) smoothing to obtain a more stable trend estimate:
\begin{equation}
\label{eq:ema_unified_rate}
\bar{\rho}(t)=\alpha \rho_u(t)+(1-\alpha)\bar{\rho}(t-\Delta t)
\end{equation}
where $\alpha$ is the EMA smoothing coefficient. Here, \(\bar{\rho}(t)\) denotes the EMA-smoothed attached-set pressure growth rate. This smoothed rate captures the recent trend of profiling pressure while reducing sensitivity to short-term noise.

The second state variable is the normalized budget error, which measures how far the current unified profiling ratio exceeds the configured unified target ratio:
\begin{equation}
\label{eq:heartbeat_error}
e(t)=\max\left(\frac{R(t)}{R_u}-1,\;0\right)
\end{equation}
This definition makes \(e(t)=0\) whenever the unified ratio is at or below the target, and increases only when the aggregate profiling ratio exceeds the target.

\subsubsection{Scale Factor and Adaptive Heartbeat Interval}

\sysname combines the two state variables into a single scale factor that determines how aggressively the heartbeat frequency should be:
\begin{equation}
\label{eq:scale_factor}
s(t)=\frac{1}{1+K_e\,e(t)+K_r\,\bar{\rho}(t)}.
\end{equation}
Here, \(K_e\) and \(K_r\) control the sensitivity of heartbeat pacing to the current excess above the target and the recent growth trend, respectively. \(K_e\) is dimensionless, and \(K_r\) has units of time.

The actual heartbeat interval scales the base interval and is clipped to a valid range:
\begin{equation}
\label{eq:adaptive_sleep}
\tau(t)=\mathrm{clip}\!\left(\tau_0 s(t),\;\tau_{\min},\;\tau_{\max}\right)
\end{equation}
Here, \(\tau_0\) denotes the base heartbeat interval, and \(\tau_{\min}\) and \(\tau_{\max}\) denote the lower and upper bounds on the heartbeat interval, respectively.

\subsubsection{Adaptive Pacing Behavior}

The adaptive heartbeat mechanism causes the monitoring heartbeat interval to vary dynamically with runtime conditions rather than remain fixed throughout execution. During bursty periods, when the attached-set profiling pressure \(R(t)\) rises rapidly or exceeds the unified target \(R_u\), the budget error \(e(t)\) and the smoothed unified rate \(\bar{\rho}(t)\) increase. This reduces the scale factor and shortens the heartbeat interval, allowing the controller to wake up more frequently and respond to growing profiling pressure.

During quiet or stable phases, the unified ratio may remain below target and the smoothed rate approach zero. The interval lengthens as growth pressure subsides; at \(e(t)=\bar{\rho}(t)=0\), it returns to the bounded base interval. Heartbeat wake-ups are then less frequent than during the accelerated burst phase.

The key difference from a fixed heartbeat design is that monitoring effort is no longer constant over time. Adaptive pacing adjusts the controller's responsiveness to the current runtime condition, coupling the timing of monitoring with the attachment decisions made at each heartbeat.

\section{Experimental Setup}

\subsection{Platform and Implementation}

The controlled-workload experiments were conducted on Vista~\cite{vista_user_guide} at the Texas Advanced Computing Center (TACC). Unless otherwise specified, these experiments were run on a single compute node running Rocky Linux 9.7. Each node is equipped with a 72-core ARM Neoverse-V2 processor and 116\,GiB of DDR5 CPU memory. The large-scale MILC experiments use Frontera~\cite{10.1145/3311790.3396656}, as detailed in Section~\ref{sec:application}.

\sysname was built using the NVIDIA HPC SDK (NVHPC 24.7), with CMake 4.1.1 as the build system. The experimental software environment included OpenMPI 5.0.5, UCX 1.20.0, and UCC 1.7.0. Our implementation extends the original \sysname runtime with the mechanisms described in Section~\ref{Architecture}, including unified budgeting, rate-aware prioritization, and adaptive heartbeat pacing, while preserving the original per-target heartbeat control as the baseline layer.

\subsection{Metrics}
\label{sec:metrics}

We use the following metrics to evaluate profiling coverage, estimated instrumentation cost, and controller responsiveness in the controlled workloads.

\paragraph{Call Coverage}
Call coverage measures the fraction of target invocations observed by the profiler:
\begin{equation}
C = {N_p}/{N_t},
\end{equation}
where $N_p$ is the number of profiled calls and $N_t$ is the total number of calls to a target function. Higher coverage generally incurs additional instrumentation cost but does not necessarily imply greater timing accuracy. For the randomized workload, we normalize observed calls by the nominal expected call count and denote the resulting metric by $C_{\mathrm{exp}}$.

\paragraph{Estimated Instrumentation Cost}
We estimate the instrumentation cost from the number of observed calls and the estimated per-call profiling cost. Let $N_i$ denote the observed calls to target $i$, $P_i$ its active thread count, and $c_p$ the estimated profiling cost per call. The estimated absolute cost is
\begin{equation}
\widehat H_{\mathrm{abs}}
= \sum_i \left\lceil \frac{N_i}{P_i} \right\rceil c_p.
\end{equation}
For single-threaded targets, this reduces to $c_p\sum_i N_i$. The thread-count normalization approximates the cost per active thread and does not necessarily represent critical-path execution delay.

The estimated relative instrumentation cost is
\begin{equation}
\widehat H_{\mathrm{rel}}
= {\widehat H_{\mathrm{abs}}}/{t},
\end{equation}
where $t$ is the application execution time.

\paragraph{Over-Budget Exposure}
Over-budget exposure measures the duration for which the sampled profiling pressure exceeds the configured budget. Let $R_i$ denote the attached-set profiling pressure at heartbeat tick $i$, $R_u$ the target ratio, and $t_i$ the corresponding time. We define
\begin{equation}
E = \sum_i \mathbf{1}(R_i > R_u)(t_{i+1}-t_i),
\end{equation}
where $\mathbf{1}(\cdot)$ is the indicator function. Because heartbeat intervals vary, this metric characterizes controller-observed exposure rather than the exact duration of budget violations between samples.

\section{Controlled Evaluation}
\label{sec:controlled}

We first use controlled workloads to examine the mechanisms introduced in Section~\ref{Architecture}. The many-target comparison establishes the role of unified budgeting; regular and randomized workloads examine budget allocation; phase-changing and quiet workloads characterize adaptive pacing; and a rate-sensitivity sweep examines the associated trade-off.

\subsection{Unified Budgeting under Many Targets}
\label{sec:many_targets}

To evaluate the role of unified budgeting, we construct a many-target workload containing 100 instrumented functions. These targets are intentionally designed to span different frequency--cost regimes, so that no single target is individually extreme, while their aggregate profiling cost can still become substantial when many of them remain active at the same time. This setting is intended to expose the limitation of purely local control, which evaluates targets independently but does not directly regulate the sum of their profiling overheads.

The 100 targets are divided into three groups. Targets 0--59 form a high-frequency, lighter-cost group, with invocation period 15 and per-call work size 500. Targets 60--79 form a medium-frequency, medium-cost group, with period 20 and work size 1000. Targets 80--99 form a lower-frequency, heavier-cost group, with period 25 and work size 1500. The total execution length is fixed at 2{,}000{,}000 iterations.

We compare three configurations: (1) the original per-target-only mechanism, in which the per-target overhead ratio is set to 0.005 and unified control is disabled; (2) a unified-only configuration, in which the unified target ratio \(R_u\) is set to 0.05 and the per-target policy is disabled; and (3) the full design, in which both mechanisms are enabled with a per-target overhead ratio of 0.005 and a unified target ratio \(R_u\) of 0.05. The workload is kept unchanged across all configurations. This experiment examines whether unified coordination keeps aggregate profiling cost near the desired ratio in a many-target setting, and how combining unified and local control changes retained coverage.

\begin{table}[!htbp]
\centering
\caption{Results for the many-target workload under three control configurations.}
\label{tab:global_budgeting_many_targets}
\begin{tabular}{c|c|c|c|c}
\hline
\textbf{Config.} & $\mathbf{\widehat H_{\mathrm{rel}}}$ (\%) & \textbf{G1 C (\%)} & \textbf{G2 C (\%)} & \textbf{G3 C (\%)} \\
\hline
Per-target & 23.83 & 100.00 & 100.00 & 99.67 \\
Unified    & 5.58  & 0.02   & 90.00  & 100.00 \\
Both on    & 6.70  & 29.13  & 98.58  & 99.68 \\
\hline
\end{tabular}
\end{table}

Table~\ref{tab:global_budgeting_many_targets} shows the limitation of per-target-only control: estimated instrumentation-call cost reaches 23.83\% even though no individual target is extreme. Aggregate cost becomes excessive when many targets remain active simultaneously.

Enabling unified budgeting changes this behavior substantially. With unified-only control, estimated instrumentation-call cost falls to 5.58\%, demonstrating effective regulation of aggregate profiling cost. However, this reduction comes with a very aggressive change in coverage distribution. The high-frequency lighter-cost group G1 is almost entirely suppressed, while G2 and G3 remain largely preserved. Unified-only control therefore approaches the configured ratio by sharply pruning the group that accumulates profiling cost most rapidly.

The full design, with both unified and per-target control enabled, provides a different balance. Its estimated instrumentation-call cost is 6.70\%, still far below the per-target-only case, while the retained coverage is substantially improved compared with unified-only control. In particular, G1 recovers from nearly zero coverage to 29.13\%, while G2 and G3 remain close to fully profiled. Relative to unified-only control, the combined configuration retains more coverage at a modestly higher estimated cost.

This experiment demonstrates the importance of unified coordination and the complementary estimated-cost--coverage trade-offs of local and unified control. We next examine how the configured budget changes the allocation of profiling effort across targets.

\subsection{Profiling Allocation under Different Budgets}
\label{Effectiveness}
We next examine profiling allocation under different unified budgets using two workloads. The first is a regular workload with deterministic invocation patterns, which provides a structured baseline for examining how the controller allocates profiling effort under different unified budgets. The second is a multi-threaded random workload, in which the invocation pattern is stochastic while the overall scale of activity is preserved.

In both cases, we vary the unified target ratio \(R_u\) and analyze the resulting trade-off between estimated call cost and coverage. We begin with the regular workload and then turn to the randomized variant.

\subsubsection{Regular Workload}

We first use a regular workload with deterministic invocation patterns. The workload contains three targets with deliberately different frequency--cost characteristics: T1 is a low-frequency, high-cost DGEMM (double-precision matrix multiplication) kernel, T2 is a high-frequency, medium-cost loop kernel, and T3 is a very-high-frequency, low-cost trivial function. This construction is intended to expose different profiling-overhead growth behaviors under instrumentation. In particular, a target such as T3 can accumulate profiling cost rapidly because the instrumentation overhead may dominate its own execution cost, whereas a target such as T1 is much less sensitive to profiling perturbation. T2 serves as an intermediate case between these two extremes. We vary \(R_u\) over 0.03, 0.045, and 0.06.

\begin{table}[!htbp]
\centering
\caption{Regular workload results under different unified profiling budgets.}
\label{tab:regular_workload}
\begin{tabular}{c|c|c|c|c}
\hline
$\mathbf{R_u}$ & $\mathbf{\widehat H_{\mathrm{rel}}}$ (\%) & \textbf{T1 C (\%)} & \textbf{T2 C (\%)} & \textbf{T3 C (\%)} \\
\hline
0.03  & 3.18 & 99.36 & 1.81  & 8.22 \\
0.045 & 5.06 & 100.00 & 69.59 & 0.40 \\
0.06  & 5.54 & 100.00 & 100.00 & 0.02 \\
\hline
\end{tabular}
\end{table}

Table~\ref{tab:regular_workload} shows that increasing the unified budget raises estimated instrumentation-call cost from 3.18\% to 5.54\%, indicating that the controller exposes more profiling cost when a larger budget is allowed. The resulting improvement in coverage, however, is not uniform across targets. T1 remains almost fully profiled under all three settings, while T2 improves dramatically from 1.81\% to full coverage. In contrast, T3 is progressively suppressed as the budget increases.

This target-level divergence is important. The additional unified budget is not simply used to preserve all targets more aggressively; instead, it is selectively reallocated. T1 is infrequent and contributes little to aggregate profiling pressure, whereas T3's very high invocation frequency causes its profiling cost to accumulate quickly. As the budget is relaxed, T2 recovers while T3's coverage decreases. Overall, the regular workload demonstrates that the proposed design redistributes profiling effort selectively rather than increasing every target's coverage uniformly.

\subsubsection{Random Workload}

We next evaluate the same three-target workload under randomized invocation patterns in the multi-threaded setting with 4 threads. Compared with the regular workload, the target set, total execution length, and nominal frequency scale remain unchanged, but the invocations of T1, T2, and T3 are now controlled by Bernoulli sampling rather than fixed periodic schedules. As a result, the total number of calls to each target is no longer deterministic. Accordingly, in this experiment, the per-target $C_{\mathrm{exp}}$ values are normalized by the nominal expected call counts implied by the sampling probabilities. This introduces stochastic variation into the execution trace while preserving the same overall workload structure. In the multi-threaded case, we vary \(R_u\) over 0.03, 0.06, and 0.09.

\begin{table}[!htbp]
\centering
\caption{Random workload results under different unified profiling budgets.}
\label{tab:random_workload}
\begin{tabular}{c|c|c|c|c}
\hline
$\mathbf{R_u}$ & $\mathbf{\widehat H_{\mathrm{rel}}}$ (\%) & \textbf{T1 $C_{\mathrm{exp}}$ (\%)} & \textbf{T2 $C_{\mathrm{exp}}$ (\%)} & \textbf{T3 $C_{\mathrm{exp}}$ (\%)} \\
\hline
0.03  & 0.33 & 100.17 & 1.90  & 3.98 \\
0.06  & 0.48 & 98.88  & 1.89  & 5.96 \\
0.09  & 0.67 & 100.57 & 4.82  & 8.04 \\
\hline
\end{tabular}
\end{table}

Table~\ref{tab:random_workload} shows that, as the unified budget increases, estimated instrumentation-call cost rises from 0.33\% to 0.67\%. At the target level, T1's normalized profiled-call count remains close to 100\%. Values can exceed 100\% because the denominator is the nominal expected call count, rather than the realized count in each Bernoulli-sampled run. By contrast, T2 and T3 show higher normalized counts overall as the budget increases.

Compared with the single-threaded regular workload, the multi-threaded case shows lower relative estimated instrumentation-call cost but slower recovery for the more frequent targets. The estimate amortizes profiling cost across active threads, while concurrent execution also changes aggregate profiling activity. Both the thread count and invocation patterns differ between these workloads.

Although individual values fluctuate with the random invocation process, the results retain the contrast between the infrequent T1 target and the more frequent T2 and T3 targets. The controller adjusts profiling effort under stochastic, concurrent execution as the configured budget changes.

\subsection{Adaptive Heartbeat Pacing}
\label{sec:pacing_evaluation}

Having examined cross-target allocation, we now study how the heartbeat adjusts its monitoring interval during phase changes and sustained quiet execution.

\subsubsection{Adaptive Pacing under Phase Changes}

To examine the behavior of adaptive pacing under changing runtime conditions, we construct a two-phase workload with a quiet phase followed by a bursty phase. In Phase A, the workload remains intentionally light: only a very infrequent DGEMM target is invoked, and no high-frequency targets are active. In Phase B, the workload switches to a bursty regime in which a very-high-frequency trivial target is invoked continuously, together with a frequent small-loop target. The phase change is controlled by wall-clock time rather than iteration count, so that the resulting response can be measured directly in seconds. In our setup, the quiet phase lasts for 6 seconds and the burst phase lasts for 8 seconds.

\begin{figure}[!htbp]
\vspace{-2pt}
  \centering
  \includegraphics[width=0.96\linewidth]{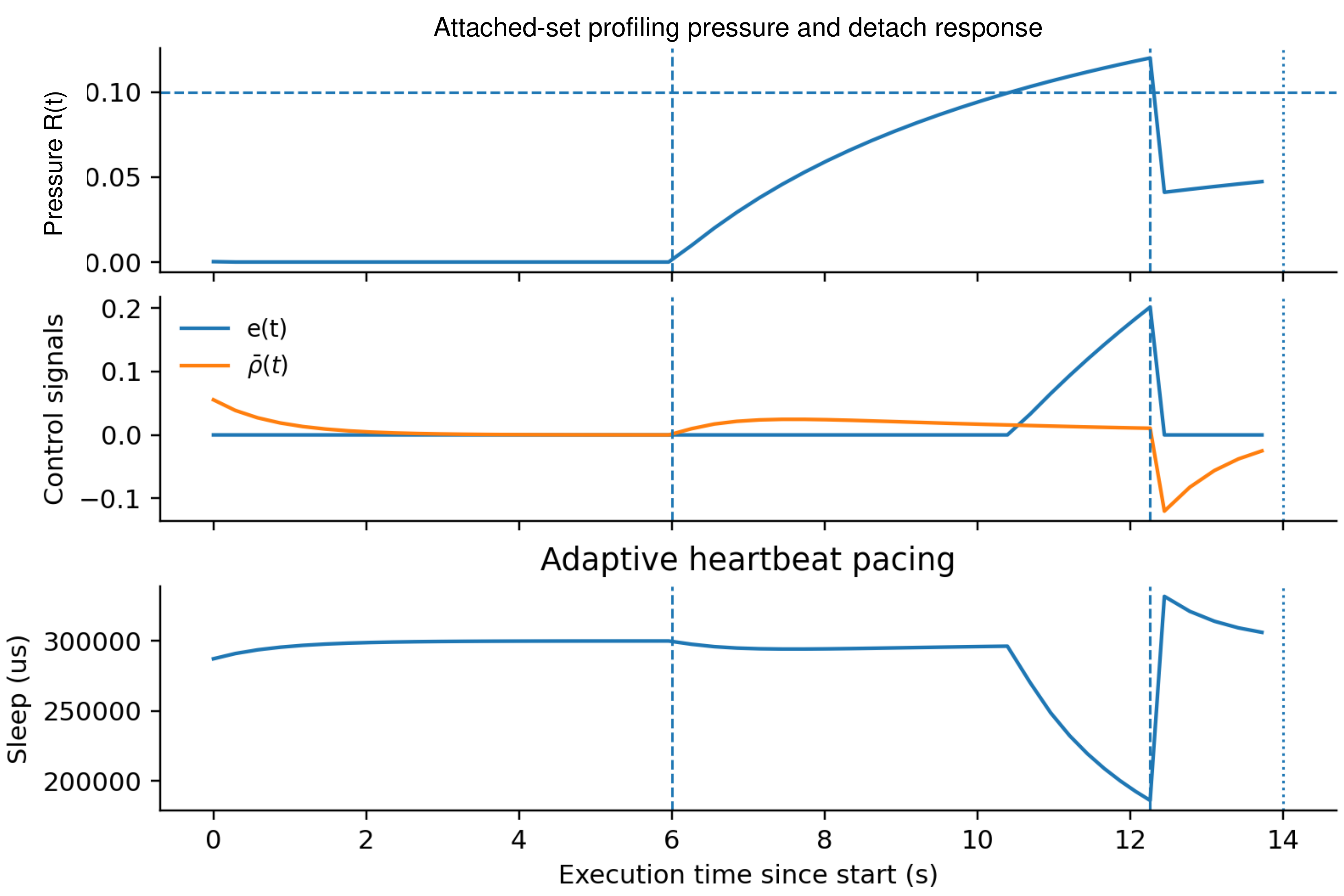}
  \caption{Controller behavior under a quiet-to-burst phase change. The top panel shows attached-set profiling pressure and the detach response, the middle panel shows the error and EMA-smoothed pressure growth rate, and the bottom panel shows the adaptive heartbeat interval.}

  \label{fig:pacing_phase_change}
  \vspace{-1pt}
\end{figure}

Figure~\ref{fig:pacing_phase_change} shows that during quiet execution \(R(t)\) remains close to zero, \(e(t)=0\), and the EMA-smoothed rate \(\bar{\rho}(t)\) decays toward zero; the heartbeat interval \(\tau(t)\) stays large. At the burst transition \(\bar{\rho}(t)\) turns positive before the overshoot error rises, providing an earlier signal of increasing pressure. The heartbeat interval \(\tau(t)\) then shortens as pressure grows. Following detachment, attached-set pressure falls, the error returns to zero, and the heartbeat interval lengthens. These phases show pacing response to rising pressure and recovery as well as quiet execution.

\subsubsection{Coverage and Application Work during Target Handoff}

We next examine whether adaptive heartbeat pacing improves profiling coverage when activity shifts between targets. A previously detached target may be readmitted before a new target becomes active, increasing attached-set profiling pressure and potentially reducing coverage of the new target. To study this interaction, we construct a timed target-handoff workload, selected through exploration and then frozen for independent validation.

The workload consists of three integer-update targets: Q provides background activity, A creates an initial high-frequency burst, and B represents the newly active target. Starting at 25~ms, Q runs at 80,000 calls/s for 1.4~s; A joins at 30,000 calls/s for 0.1~s, then bursts at 400,000 calls/s for 0.35~s while Q remains active. A 1.5-s call-free gap allows attachment states to change before B runs at 120,000 calls/s for 3~s. Recovery runs Q/B at 1,000/5,000 calls/s for 1~s, with one A cleanup call 0.3~s after B ends. Q/A/main-B rates are scaled by $0.74\,\mu\mathrm{s}$ divided by the median of five pre-arm cost probes; recovery rates remain fixed. Between calls, filler runs in a 7.375-s window. B coverage is observed/executed main-phase calls; fixed-window progress loss is the percentage reduction in filler iterations relative to the mean of two bracketing bare runs.

Unified-only control uses $R_u=0.04$, $1.2R_u/0.85R_u$ detach/reattach thresholds, readmission checks every three heartbeat ticks, EMA factor 0.3, a 300-ms base interval, and rate-based target ordering. Pacing thus changes the elapsed time between readmission opportunities. Adaptive pacing sets $K_e=60$, $K_r=0.1$, and 5--300-ms bounds. Ten randomized blocks compare adaptive, no control, and 18 fixed intervals (5--300~ms) on two same-socket physical cores. Main-B coverage bounds subtract at most executed recovery B calls from final observed B calls, capped at executed main-B calls. Three blocks at each neighboring offset (0 and 50~ms) test timing sensitivity.

\begin{figure}[!htbp]
\vspace{-2pt}
  \centering
  \includegraphics[width=\linewidth]{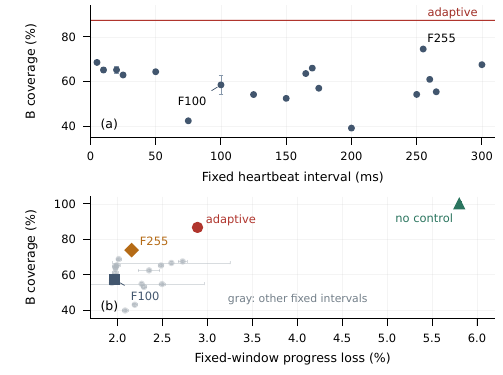}
  \caption{Timed handoff at 25~ms. (a) B coverage at 18 fixed intervals and adaptive (95\% intervals over ten blocks). (b) B coverage versus fixed-window progress loss. Fixed 100 and 255~ms, adaptive, and no control are labeled; gray points are other fixed intervals. Horizontal bars are 95\% intervals for progress loss; vertical bars show coverage-accounting bounds.}
  \label{fig:target_handoff}
\vspace{-1pt}
\end{figure}

Figure~\ref{fig:target_handoff}(a) shows adaptive covers 87.39\% of B calls versus 58.48\% at fixed 100~ms and 74.55\% at fixed 255~ms, with comparable executed-call counts across configurations. Figure~\ref{fig:target_handoff}(b) shows the coverage--work trade-off: higher and farther left are better. Adaptive loses 2.891\% of filler work versus 2.157\% at fixed 255~ms. Across ten blocks, adaptive's lower B-coverage bound exceeds the highest of 18 fixed upper bounds by 11.50 percentage points, for 0.73 more percentage points of progress loss. No control covers all B calls with 5.803\% progress loss. This advantage depends on handoff timing.

\subsubsection{Quiet-phase Efficiency}

\begin{figure}[!htbp]
\vspace{-2pt}
  \centering
  \includegraphics[width=0.96\linewidth]{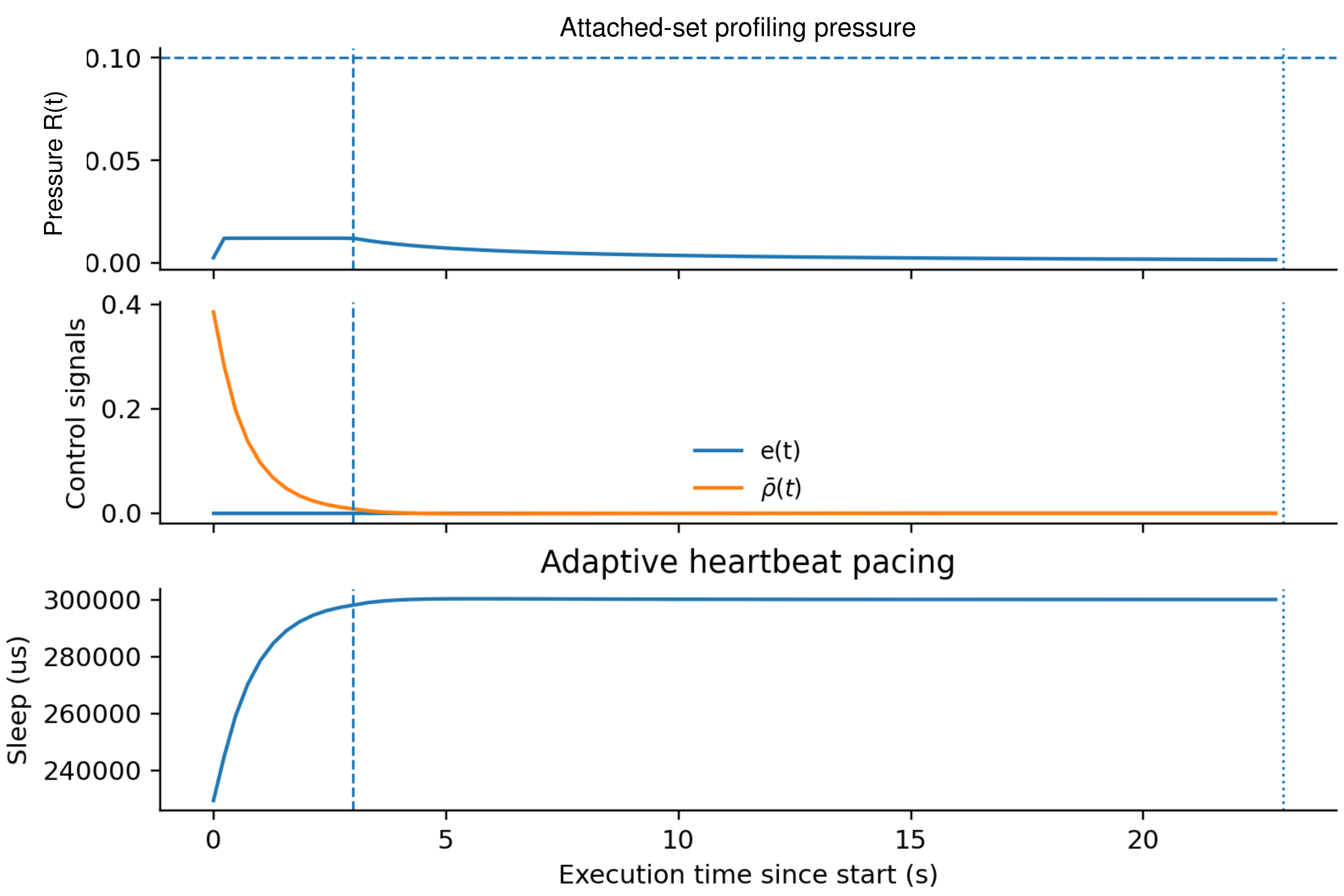}
  \caption{Controller behavior under a warmup-to-quiet workload change. The top panel shows attached-set profiling pressure, the middle panel shows the error and EMA-smoothed pressure growth rate, and the bottom panel shows the adaptive heartbeat interval.}
  \label{fig:quiet_phase_change}
  \vspace{-1pt}
\end{figure}

We evaluate quiet-phase monitoring with a short warmup followed by a long phase in which the main thread mostly sleeps and performs occasional tiny operations. The warmup starts the heartbeat under regular work. During quiet execution profiling pressure stays low, \(e(t)=0\), and \(\bar{\rho}(t)\) decays toward zero; \(\tau(t)\) rises toward its base interval, reducing heartbeat checks. Figure~\ref{fig:quiet_phase_change} shows this settling behavior.

\subsection{Rate-Sensitivity Trade-off}

We examine how \(K_r\) changes pacing under a staged burst and recovery. The workload combines a low-frequency, high-cost DGEMM kernel (\texttt{T1}), a high-frequency, medium-cost loop (\texttt{T2}), and a very-high-frequency, low-cost trivial function (\texttt{T3}). After soft-start and warmup, \texttt{T2}'s cost rises in stages during the burst, then the workload enters a lighter recovery phase.

Across runs, we fix the base interval at 0.3~s, \(R_u=0.15\), and estimated cost per call at \(8\times10^{-7}\)~s to control startup-calibration differences. Only unified heartbeat control is enabled. We set \(K_e=0\) so pacing depends on the EMA-smoothed growth term \(\bar{\rho}(t)\), vary only \(K_r\), and measure controller-observed over-budget exposure.

\begin{figure}[!htbp]
\vspace{-2pt}
  \centering
  \includegraphics[width=\linewidth]{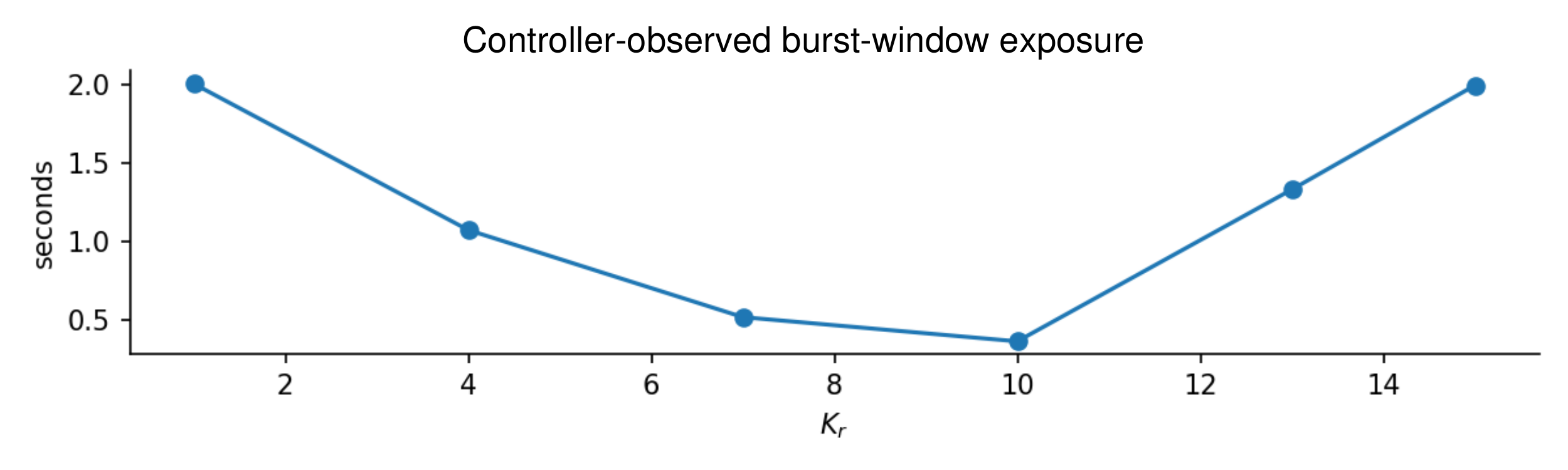}
  \caption{Controller-observed over-budget exposure during the burst window under different values of \(K_r\). For this workload, the smallest observed exposure occurs at an intermediate tested value of \(K_r\).}
  \label{fig:krate_burst_exposure}
\vspace{-1pt}
\end{figure}

The resulting trade-off is summarized in Figure~\ref{fig:krate_burst_exposure}.

Figure~\ref{fig:krate_burst_exposure} shows a U-shaped controller-observed exposure curve in this rate-only experiment. Controller-observed exposure decreases from about 2.00\,s at \(K_r=1\) to 0.37\,s at \(K_r=10\), then increases to about 1.99\,s at \(K_r=15\). The minimum occurs at \(K_r=10\) for this workload and parameter setting.

With \(K_e=0\), a small \(K_r\) weakly shortens \(\tau(t)\) during positive growth, consistent with greater controller-observed exposure; moderate \(K_r\) tightens monitoring. Higher \(K_r\) also magnifies declining trends without an error term to counter relaxation, which may explain the later exposure increase. The rate parameter affects both acceleration and relaxation, so exposure need not fall monotonically.

In the full pacing rule, the error term is also available. When the unified ratio remains above its target, a positive \(K_e e(t)\) increases the denominator of the scale factor and favors shorter intervals. This explains the complementary roles of the error and rate signals in the design.

\section{Application Profiling}
\label{sec:application}

We next evaluate how the coordinated control mechanisms affect profiling overhead and function-level observations in the MILC lattice QCD application~\cite{milc_github}. We first compare runtime control policies with a fixed target set, then examine broader-target profiling, scale-dependent behavior, and the experience with TAU's binary rewriting.

\subsection{Application and Profiling Setup}

The benchmark is drawn from the NERSC-10 Benchmark
Suite~\cite{n10_github} and uses MILC's
\texttt{su3\_rhmd\_hisq} application on a
$96\times96\times96\times192$ lattice. Each run executes a 40-step
trajectory. Experiments are conducted on 512 and 2048
Frontera~\cite{10.1145/3311790.3396656} Intel Cascade Lake nodes, with
four MPI ranks per node and twelve OpenMP threads per rank. Each profiled
configuration was repeated five times.

For \sysname{}, the initial target set contains 850 functions discovered
from the executable and linked runtime libraries, including MPI routines.
After safety filtering, 763 functions are instrumented, of which 242 are
invoked and profiled during execution. Both per-target and unified control
policies are enabled, with target overhead ratios of 0.005 and 0.05,
respectively. The base heartbeat interval is 0.01~s, with detach and
reattach factors $\alpha_d=1.2$ and $\alpha_r=0.95$. For the MILC experiments, attached-set pressure is the maximum of the aggregate recent-call cost rate and lifetime cost ratio. Detachment prioritizes each target's larger recent or lifetime contribution, while reattachment considers the oldest-detached targets first. Heartbeat pacing follows the mechanism described in Section~\ref{Architecture}.

We evaluate TAU 2.28.2 through source instrumentation (TAU Src.) and
static binary rewriting (TAU Rw.). TAU Src. requires source access and recompilation, whereas \sysname{} profiles the existing executable without either. TAU Src. therefore serves as a reference for instrumentation efficiency.
Several MILC and dependent-library functions fail to compile after TAU
instrumentation and are restored to their original versions. We also
exclude selected inlined helper functions so that the comparison focuses
on major MILC routines. The resulting TAU Src. configuration profiles 246
functions. TAU uses its default throttling settings. Target selection and execution validation for TAU Rw. are
described in Section~\ref{sec:tau_rewrite}.

For each run, function-level inclusive times are normalized by the
full wall-clock time, including I/O, multiplied by the total number of
MPI ranks (2048 at 512 nodes; 8192 at 2048 nodes).
Table~\ref{tab:milc_512} reports the arithmetic
mean and sample standard deviation of the five per-run percentages.
Wall-clock times are also summarized as mean $\pm$ sample standard
deviation over five runs. Inclusive times include nested calls.

The 193-target experiments, including TAU Rw., were run later than the
broader-target experiments. To account for differing background network
and I/O load, we use batch-specific unprofiled references: $1179\pm6$~s for the
193-target batch and $1209\pm11$~s for the 512-node broader-target batch.

For the MILC experiments, we report measured wall-clock overhead relative to the corresponding unprofiled baseline:
 $(T_{\mathrm{profiled}}-T_{\mathrm{baseline}})/T_{\mathrm{baseline}}$. Each comparison uses the baseline from the same node count and measurement batch.

\subsection{Runtime Control with an Unchanged Target Set}

To examine the contribution of runtime overhead control, we profile the
512-node benchmark with a fixed set of 193 major functions under three
policies: All enables unified and per-target control; Per-target enables
only local control; None disables both. Table~\ref{tab:milc_ablation}
compares their wall-clock overhead, and Table~\ref{tab:milc_512} presents
the corresponding function profiles beside the broader-target results.

\begin{table}[!htbp]
\centering
\caption{MILC measured wall-clock overhead under three control policies (193 targets, 512 nodes).}
\label{tab:milc_ablation}
\begin{tabular}{l|c|c}
\hline
\textbf{Configuration} & \textbf{Wall-clock (s)} & \textbf{Overhead} \\
\hline
Unprofiled baseline & $1179\pm6$ & N.A. \\
None (both disabled) & $1734\pm10$ & $47.0\%$ \\
Per-target only & $1383\pm33$ & $17.3\%$ \\
All (per-target + unified) & $1224\pm10$ & $3.8\%$ \\
\hline
\end{tabular}
\end{table}

\begin{table*}[!t]
\centering
\caption{MILC reported inclusive-time shares and measured runtime at 512 nodes.}
\label{tab:milc_512}
\label{tab:milc_combined_512}
\begingroup
\scriptsize
\setlength{\tabcolsep}{3pt}
\renewcommand{\arraystretch}{1.02}
\begin{tabular*}{\textwidth}{@{\extracolsep{\fill}}lccc|cc|c@{}}
\hline
& \multicolumn{3}{c|}{\textbf{\sysname{}: 193 targets}}
& \multicolumn{2}{c|}{\textbf{Broader-target profiles}}
& \textbf{193 targets (FAILED)} \\
\textbf{Function}
& \textbf{All} & \textbf{Per-target} & \textbf{None}
& \textbf{\sysname{}} & \textbf{TAU Src.}
& \makecell{\textbf{TAU Rw.}} \\
\hline
update & N.A. & N.A. & N.A. & $95.3\pm0.1$ & $93.4\pm0.7$ & N.A. \\
update\_h\_fermion & $89.7\pm0.4$ & $90.1\pm0.9$ & $81.9\pm0.4$ & $89.3\pm0.3$ & $87.5\pm0.8$ & $86.5\pm0.1$ \\
ks\_ratinv & $58.8\pm0.2$ & $53.6\pm0.7$ & $42.0\pm0.2$ & $58.8\pm1.4$ & $57.7\pm0.4$ & $50.2\pm0.4$ \\
ks\_multicg\_field & $58.8\pm0.2$ & $53.6\pm0.7$ & $42.0\pm0.2$ & $58.8\pm1.4$ & $57.7\pm0.4$ & $50.2\pm0.4$ \\
ks\_multicg\_offset\_field\_qphix & $58.8\pm0.2$ & $53.6\pm0.7$ & $42.0\pm0.2$ & $58.8\pm1.4$ & $57.7\pm0.4$ & $50.2\pm0.4$ \\
ks\_multicg\_offset\_field\_qphix\_F & $\mathbf{58.8\pm0.2}$ & $\mathbf{53.6\pm0.7}$ & $\mathbf{42.0\pm0.2}$ & $58.8\pm1.4$ & N.A. & $50.2\pm0.4$ \\
QPHIX\_F3\_asqtad\_invert\_multi & N.A. & N.A. & N.A. & $58.0\pm1.4$ & N.A. & N.A. \\
qphix\_ks\_dslash\_F & $45.3\pm0.4$ & $40.2\pm1.0$ & $31.9\pm0.2$ & $43.7\pm1.1$ & N.A. & $36.7\pm0.5$ \\
eo\_fermion\_force\_multi & $33.9\pm0.2$ & $38.7\pm0.6$ & $41.0\pm0.4$ & $33.3\pm1.0$ & $32.6\pm0.3$ & $38.3\pm0.3$ \\
fermion\_force\_multi\_hisq\_cpu & $33.9\pm0.2$ & $38.6\pm0.6$ & $41.0\pm0.4$ & $33.3\pm1.0$ & $32.5\pm0.3$ & $38.3\pm0.3$ \\
\makecell[l]{fn\_fermion\_force\_multi\_\\hisq\_smearing} & $33.2\pm0.2$ & $37.7\pm0.6$ & $40.3\pm0.4$ & $32.6\pm1.0$ & $31.8\pm0.3$ & $37.5\pm0.3$ \\
link\_transport\_connection\_hisq & $20.8\pm0.1$ & $23.8\pm0.4$ & $23.9\pm0.3$ & $20.5\pm0.6$ & $19.9\pm0.2$ & $22.5\pm0.1$ \\
MPI\_Wait & N.A. & N.A. & N.A. & $18.0\pm1.4$ & $16.3\pm1.3$ & N.A. \\
MPI\_Allreduce & N.A. & N.A. & N.A. & $10.6\pm1.8$ & $8.6\pm1.1$ & N.A. \\
wait\_gather & $7.6\pm0.2$ & $16.8\pm1.0$ & $5.7\pm0.7$ & $8.4\pm1.5$ & N.A. & $7.1\pm0.3$ \\
link\_gather\_connection\_hisq & $6.05\pm0.05$ & $8.4\pm0.3$ & $4.3\pm0.2$ & $6.1\pm0.4$ & $5.8\pm0.2$ & $5.5\pm0.1$ \\
MPI\_Isend & N.A. & N.A. & N.A. & $4.2\pm0.1$ & $4.3\pm0.1$ & N.A. \\
f\_meas\_imp\_field & N.A. & N.A. & N.A. & $3.1\pm0.1$ & $3.0\pm0.1$ & N.A. \\
mat\_invert\_uml\_field & N.A. & N.A. & N.A. & $3.0\pm0.1$ & $3.0\pm0.1$ & N.A. \\
ks\_congrad\_field & N.A. & N.A. & N.A. & $3.0\pm0.1$ & $3.0\pm0.1$ & N.A. \\
\hline
u3\_unitarize\_analytic & $0.121\pm0.002^{*}$ & $0.837\pm0.011^{*}$ & $0.682\pm0.004$ & $0.127\pm0.007^{*}$ & N.A. & $0.0506\pm0.0008^{\dagger}$ \\
mult\_su3\_an & $0.088\pm0.005^{*}$ & $0.293\pm0.001^{*}$ & $82.9\pm0.5$ & $0.102\pm0.014^{*}$ & N.A. & $0.0221\pm0.0003^{\dagger}$ \\
reunit\_su3 & $\mathbf{0.072\pm0.001^{*}}$ & $\mathbf{0.412\pm0.009}$ & $\mathbf{0.327\pm0.002}$ & $0.074\pm0.001^{*}$ & N.A. & $0.0432\pm0.0007^{\dagger}$ \\
node\_index & $0.0059\pm0.0002^{*}$ & $0.324\pm0.003^{*}$ & $0.398\pm0.002$ & $0.00655\pm0.00022^{*}$ & $0.00125\pm0.00003^{\dagger}$ & $0.00153\pm0.00002^{\dagger}$ \\
su3\_adjoint & $0.063\pm0.004^{*}$ & $0.263\pm0.001^{*}$ & $48.0\pm0.3$ & $0.070\pm0.008^{*}$ & N.A. & $0.0187\pm0.0003^{\dagger}$ \\
setup & $0.64\pm0.02$ & $0.56\pm0.01$ & $10.6\pm0.3$ & $0.60\pm0.03$ & N.A. & $7.30\pm0.17$ \\
make\_lattice & $0.541\pm0.005$ & $0.483\pm0.011$ & $9.72\pm0.06$ & $0.516\pm0.015$ & $1.86\pm0.05$ & $2.81\pm0.04$ \\
\hline
Application time (s) & $1224\pm10$ & $1383\pm33$ & $1734\pm10$ & $1282\pm36$ & $1290\pm33$ & $1409\pm22$ \\
Unprofiled reference (s) & $1179\pm6$ & $1179\pm6$ & $1179\pm6$ & $1209\pm11$ & $1209\pm11$ & $1179\pm6$ \\
Overhead & $3.8\%$ & $17.3\%$ & $47.0\%$ & $6.1\%$ & $6.7\%$ & $19.5\%^{f}$ \\
\hline
\end{tabular*}
\endgroup
\vspace{1mm}
\begin{minipage}{\textwidth}
\scriptsize
Function entries: observed inclusive time (\%), mean $\pm$ sample SD over five runs; detached calls are not extrapolated. The overhead row reports measured wall-clock overhead. N.A.: no comparable function entry (absent target, no observation, or unavailable report); TAU Src. has no exact \texttt{su3\_adjoint} or \texttt{setup} row.\\
$^{*}$ Detachment and reattachment observed. $^{\dagger}$ Throttled by TAU.
$^{f}$ TAU Rw. failed benchmark-output validation; 19.5\% is its baseline-relative runtime difference.
\end{minipage}
\end{table*}

Combined control yields $1224\pm10$~s ($3.8\%$ overhead).
Disabling unified control increases runtime to $1383\pm33$~s
($17.3\%$); disabling both controls increases it to $1734\pm10$~s
($47.0\%$). With the target set fixed, this progression demonstrates
how runtime control limits aggregate instrumentation cost.

The fixed-193-target columns of Table~\ref{tab:milc_512} show how control changes the reported time distribution. \texttt{mult\_su3\_an} accounts for $82.9\pm0.5\%$ with None, $0.293\pm0.001\%$ with Per-target, and $0.088\pm0.005\%$ with All. \texttt{su3\_adjoint} similarly changes from $48.0\pm0.3\%$ with None to $0.063\pm0.004\%$ with All. The hotspot hierarchy shifts: \texttt{ks\_ratinv} accounts for $42.0\%$, $53.6\%$, and $58.8\%$, respectively. These shares reflect observed calls, instrumentation cost, and each run's wall-clock denominator.

The profiler dynamically detaches and re-attaches routines such as \texttt{mult\_su3\_an}, \texttt{su3\_adjoint}, \texttt{node\_index}, and \texttt{u3\_unitarize\_analytic}, marked $^{*}$ in Table~\ref{tab:milc_512}. These interventions suppress costly instrumentation and later restore observation; the displayed inclusive shares cover observed calls only.

The fixed-target call counts show the distinction: relative to the None five-run mean, \texttt{mult\_su3\_an} has 0.0696\% as many observed calls with All, while \texttt{update\_h\_fermion} retains the same count. Attachment changes observed-call counts; elapsed time measures runtime perturbation.

\subsection{Broader-target Profiles and Scale-dependent Behavior}

Table~\ref{tab:milc_512} presents the 20 largest inclusive-time entries from the broader-target \sysname{} profile and the additional functions illustrating adaptive profiling, beside the separately labeled 193-target ablation. The broader-target \sysname{} and TAU Src. profiles identify the same dominant hotspot hierarchy. For example, \texttt{ks\_ratinv} accounts for $58.8\%$ and $57.7\%$, and \texttt{eo\_fermion\_force\_multi} for $33.3\%$ and $32.6\%$, respectively. This agreement shows that adaptive instrumentation retains the application's major performance structure.

We next compare profiling cost at the two reported scales. At 512 nodes,
\sysname{} and TAU Src. incur overheads of $6.1\%$ and $6.7\%$,
respectively. At 2048 nodes (8192 MPI ranks), \sysname{} profiles the existing executable with $5.8\%$ mean overhead, close to the configured 5\% target. In contrast, TAU Src. reaches approximately
$21.3\%$.
This contrast highlights the benefit of coordinated overhead control at
the larger scale. At 2048 nodes, the five-run mean \texttt{ks\_ratinv}
share is $63.9\%$ with \sysname{} and $63.2\%$ with TAU Src.
The five-run mean \texttt{MPI\_Allreduce} share grows from $10.6\%$ and $8.6\%$ at 512 nodes
to $31.8\%$ and $31.3\%$, respectively, at
2048 nodes. Together, these observations show that \sysname{}
retains important scale-dependent performance information while keeping
its instrumentation overhead near the configured target, without the
source-level rebuild required by TAU Src.

\subsection{Static Binary Rewriting}
\label{sec:tau_rewrite}

TAU's Dyninst-based binary rewriting provides a closer comparison to
\sysname{}'s source-free deployment, so we test this workflow as well.

Starting from the TAU Src. target set, some targets triggered errors in the rewriting workflow. We manually excluded the problematic functions, leaving a subset of 193 functions for which the rewritten executable could run and produce profile reports. The rewritten executable exited normally and produced MILC's final output. However, inspection of its run log showed that the expected measurement-phase output was entirely absent. We therefore classify this run as a benchmark-validation failure and label its results
\textbf{TAU Rw. (FAILED)} in Table~\ref{tab:milc_512}.

Its reports show a different time distribution: \texttt{ks\_ratinv}
accounts for about $50\%$, versus about $59\%$ in the original-executable
profiles. The report also lacks entries present in \sysname{}'s profile,
including the outer \texttt{update} region and
\texttt{QPHIX\_F3\_asqtad\_invert\_multi}. The reported $1409\pm22$~s
corresponds to a $19.5\%$ difference from the later-batch $1179\pm6$~s
reference, excluding the one-time rewrite cost. Its timings and profiles
are retained as a record of this attempt rather than an equivalent-work
comparison. These observations document the target-selection and
execution-validation effort encountered with this rewriting configuration.

\section{Conclusion}

We present a unified, cost-adaptive profiling framework that extends \sysname's per-target control with coordinated budgeting, rate-aware prioritization, and adaptive heartbeat pacing. By jointly regulating instrumentation attachment and monitoring frequency, the framework responds to changing profiling pressure while balancing observation coverage against runtime cost.

Controlled experiments demonstrate the complementary roles of these mechanisms. Unified budgeting coordinates profiling cost across multiple active targets, while adaptive pacing adjusts controller responsiveness as application behavior changes. A target-handoff experiment further demonstrates how adaptive pacing can preserve coverage of newly active functions that fixed-interval monitoring may miss.

Large-scale MILC experiments demonstrate the practical value of coordinated control. With an unchanged 193-function target set at 512 nodes, combined control reduces measured wall-clock overhead from 17.3\% under per-target control to 3.8\%. At 2048 nodes, \sysname incurs 5.8\% mean overhead, compared with 21.3\% for TAU source instrumentation, while retaining the major computational hotspots and scale-dependent communication behavior. These results show that coordinated runtime control enables useful function-level profiling at practical overhead on the evaluated HPC workloads.

\section*{Acknowledgment}

This work is supported by the National Science Foundation through the \Funding award. The authors also acknowledge AI tools including Gemini, ChatGPT, and Claude that helped revise the manuscript.

\clearpage
\bibliographystyle{IEEEtran}
\bibliography{ipdps27-references}

\end{document}